\documentclass[%
reprint,
superscriptaddress,
amsmath,amssymb,
aps,
pra,
showpacs,
showkeys,
onecolumn
]{revtex4-2}
\usepackage{graphicx}
\usepackage{dcolumn}
\usepackage{bm}
\usepackage{braket}
\usepackage{color}
\usepackage{hyperref}
\usepackage{listings}
\usepackage{caption}
\usepackage{subcaption}

\begin{document}

\title{From Maxwell Equations to Oscillator Algebra: Vector Modes of Parabolic Graded-Index Fibers}

\author{S.I. Pavlik}
\email{sipavlik@yahoo.com}
\affiliation{Independent Researcher, Zaporizhzhia 69104, Ukraine}

\date{\today}

\begin{abstract}
We develop an operator formulation of vector modes in parabolic graded-index optical fibers starting from the Maxwell equations in the weak-guidance regime. For a quadratic refractive-index profile, the transverse Maxwell equation is reduced to a two-dimensional oscillator representation with additional vector corrections arising from the polarization structure of the electromagnetic field. Using complex coordinates and oscillator ladder operators, the transverse operator is expressed in an algebraic form. Projection onto the lowest oscillator manifolds allows the vector problem to be analyzed in a finite-dimensional space with an invariant block structure determined by excitation-parity conservation. This structure provides an analytical description of vector-induced mode coupling, polarization-dependent spectral splittings, and hybrid polarization--orbital modes. The formulation establishes a direct connection between Maxwell waveguide theory and oscillator algebra for analyzing vector effects in parabolic graded-index fibers.
\end{abstract}


                             
\maketitle


\section{Introduction}

Graded-index (GRIN) optical fibers constitute an important class of optical waveguides whose refractive-index profile provides efficient transverse confinement and reduced modal dispersion. Among the various index distributions employed in optical waveguides, the parabolic profile occupies a distinguished position because of its high degree of symmetry and the existence of analytical solutions that are generally unavailable for arbitrary refractive-index landscapes \cite{snyder1983optical,ghatak1998introduction}. Consequently, parabolic GRIN fibers have long served as a model system for investigating both the fundamental physics of guided waves and practical aspects of fiber optics.

Strictly speaking, the parabolic-index model is an idealization, since a quadratic refractive-index profile cannot extend to arbitrarily large radii. Nevertheless, for weakly guiding fibers the guided modes remain concentrated near the fiber axis, where the actual refractive-index distribution is accurately approximated by a parabola. In this regime, the infinite parabolic model captures the essential modal properties of realistic GRIN fibers while retaining the considerable advantage of exact analytical solvability \cite{snyder1983optical}.

The propagation of electromagnetic waves in optical fibers is governed by
Maxwell's equations. In the weak-guidance regime, where the refractive-index
contrast between the core and cladding is small, the full vector problem
reduces to an effective scalar wave equation that forms the basis of the
familiar linearly polarized (LP) mode description
\cite{gloge1971weakly,snyder1983optical}. For a parabolic refractive-index
profile, this scalar equation becomes mathematically equivalent to the
two-dimensional isotropic harmonic oscillator, so that the guided modes can be
represented in either the Hermite--Gaussian or Laguerre--Gaussian basis
\cite{ghatak1998introduction,sauter1989harmonic}. This correspondence between
fiber modes and oscillator dynamics provides a useful mechanical analogy for
interpreting guided-wave propagation \cite{black1985fiber}. The oscillator
analogy provides a natural interpretation of the modal spectrum in terms of
equally spaced eigenvalues and characteristic degeneracies of the isotropic
harmonic oscillator \cite{davydov2013quantum}. In the two-dimensional case,
these degenerate manifolds possess a finite-dimensional SU(2) dynamical
symmetry, which provides a convenient algebraic classification of the
oscillator states.

The oscillator representation also establishes a direct connection between guided-wave optics and structured optical fields carrying orbital angular momentum (OAM). In particular, the Laguerre--Gaussian basis naturally describes modes with well-defined orbital angular momentum, while the Hermite--Gaussian and Laguerre--Gaussian representations constitute equivalent bases of the same oscillator Hilbert space related by unitary transformations \cite{allen1992orbital}. More broadly, these correspondences place parabolic GRIN fibers within the wider framework of quantum-optical analogies realized in photonic systems \cite{longhi2009quantum}.

Although the scalar approximation successfully describes most modal properties of weakly guiding fibers, it neglects the vector nature of the electromagnetic field. Retaining the full Maxwell equations introduces coupling between polarization and orbital degrees of freedom through spin--orbit interaction, leading to polarization-dependent corrections to the propagation constants and partial lifting of the scalar degeneracies \cite{bliokh2015spin,bhandari2021polarization}. Understanding these vector corrections is essential for describing structured light in optical fibers and for analyzing the fine structure of the guided-mode spectrum.

In the present work, we develop a unified algebraic formulation of parabolic GRIN fibers starting directly from the vector Maxwell equations. We show that, in the weak-guidance regime, the transverse vector wave equation naturally separates into a scalar harmonic-oscillator contribution and vector spin--orbit corrections. By introducing complex coordinates and bosonic ladder operators, we reformulate the problem as a spinor oscillator operator that explicitly reveals its symmetry structure. The scalar eigenmodes are constructed algebraically and related to their Hermite--Gaussian and Laguerre--Gaussian representations. We then introduce a finite-dimensional projection onto the lowest oscillator manifolds, where the conservation of excitation parity leads to a block decomposition of the vector operator. This structure enables an analytical perturbative treatment of the spin--orbit interaction, yielding polarization-dependent level splittings and hybridized vector eigenmodes within the truncated modal space.

\section{Vector Mode Structure in a Parabolic GRIN Fiber}
\subsection{Vector Wave Equation and Weak-Guidance Approximation}

The propagation of electromagnetic waves in optical fibers is governed by Maxwell's equations. 
In the weak-guidance regime, where the refractive-index contrast between core and cladding is small, 
the full vector problem can be reduced to an effective scalar wave equation \cite{snyder1983optical, ghatak1998introduction}. 
Nevertheless, to capture polarization-dependent effects and spin--orbit coupling, 
it is essential to retain the vector structure of the field \cite{bliokh2015spin,bhandari2021polarization}.

We consider a circular gradient-index fiber with characteristic radius $\rho$ and a parabolic refractive-index profile. 
The transverse coordinates are normalized by $\rho$, so that the variables $(x,y,z)$ used below are dimensionless. 
Assuming monochromatic electromagnetic fields with harmonic time dependence $\exp(-i\omega t)$, 
Maxwell's equations lead to the vector wave equation
\begin{equation}
\nabla^2\mathbf E
-
\nabla(\nabla\cdot\mathbf E)
+
k^2 n^2 \mathbf E
=
0,
\label{eq:vector_wave}
\end{equation}
where $k=\omega/c$.

Using the condition
\begin{equation}
\nabla\cdot(n^2\mathbf E)=0,
\label{eq:div_condition}
\end{equation}
Eq.~(\ref{eq:vector_wave}) can be rewritten as
\begin{equation}
\nabla^2\mathbf E
+
k^2 n^2(\mathbf r)\mathbf E
+
\nabla
\left(
\frac{(\nabla n^2)\cdot\mathbf E}{n^2}
\right)
=
0.
\label{eq:vector_wave_rewritten}
\end{equation}

We adopt the parabolic GRIN profile
\begin{equation}
n^2(r)
=
n_0^2
\left(
1-2\Delta r^2
\right),
\qquad
r^2=x^2+y^2,
\label{eq:parabolic_profile}
\end{equation}
where
\begin{equation}
\Delta=
\frac{n_0^2-n_{\mathrm{cl}}^2}{2n_0^2},
\label{eq:delta_definition}
\end{equation}
is the weak-guidance parameter, $n_0$ is the maximum core refractive index, and $n_{\mathrm{cl}}$ is the cladding refractive index.

In the weak-guidance approximation $\Delta\ll1$, the denominator in the last term of Eq.~(\ref{eq:vector_wave_rewritten}) 
may be replaced by $n_0^2$. Assuming harmonic propagation along the fiber axis,
\begin{equation}
\mathbf E(x,y,z)
=
\mathbf e(x,y)e^{i\beta z},
\label{eq:propagation_ansatz}
\end{equation}
we obtain the transverse vector equation
\begin{equation}
\nabla_\perp^2\mathbf e
+
U^2\mathbf e
-
V^2r^2\mathbf e
-
4\Delta\nabla_\perp(xe_x+ye_y)
=
0,
\label{eq:transverse_equation}
\end{equation}
where
\begin{equation}
U^2
=
\rho^2(k^2n_0^2-\beta^2),
\qquad
V^2
=
2\Delta\rho^2 k^2 n_0^2.
\label{eq:UV_parameters}
\end{equation}

Equation~(\ref{eq:transverse_equation}) reveals the harmonic-oscillator structure of the transverse confinement,
with the last term representing vectorial corrections beyond the scalar approximation.
This term gives rise to spin--orbit coupling and polarization-dependent corrections to the propagation constants,
lifting part of the degeneracy of the scalar spectrum.

\subsection{Complex Coordinate and Circular Basis Representation}

The rotational symmetry of the transverse confinement suggests introducing complex coordinates, in which the two-dimensional oscillator structure takes a particularly simple form. Introducing $z = x + i y$ and $z^* = x - i y$, 
the radial coordinate becomes $r^2 = z z^*$, while the transverse Laplacian 
takes the compact form $\nabla_\perp^2 = 4\,\partial_z \partial_{z^*}$, 
with $\partial_z = \tfrac12(\partial_x - i\partial_y)$ and 
$\partial_{z^*} = \tfrac12(\partial_x + i\partial_y)$.

For the polarization structure we employ the circular combinations 
$e_\pm = e_x \pm i e_y$, corresponding to right- and left-handed 
circular polarizations. Substituting these definitions into 
Eq.~(\ref{eq:transverse_equation}) yields the coupled system
\begin{equation}
4\partial_z \partial_{z^*} e_+ + (U^2 - V^2 z z^*) e_+
- 4\Delta\left(e_+ + z^* \partial_{z^*} e_+ + z \partial_{z^*} e_-\right) = 0,
\label{eq:coupled_plus}
\end{equation}
\begin{equation}
4\partial_z \partial_{z^*} e_- + (U^2 - V^2 z z^*) e_-
- 4\Delta\left(e_- + z^* \partial_z e_+ + z \partial_z e_-\right) = 0.
\label{eq:coupled_minus}
\end{equation}

Collecting the two components into a spinor
\begin{equation}
\Psi =
\begin{pmatrix}
e_+ \\
e_-
\end{pmatrix},
\label{eq:spinor}
\end{equation}
the system can be written in operator form
\begin{equation}
\hat H \Psi = U^2 \Psi.
\label{eq:eigenvalue_problem}
\end{equation}

The operator $\hat H$ naturally separates into a scalar part,
\begin{equation}
\hat H_0 =
\left(-4\partial_z \partial_{z^*} + V^2 z z^*\right)\mathbb{I},
\label{eq:H0}
\end{equation}
describing harmonic confinement, and an interaction part
\begin{equation}
\hat H_{\mathrm{int}} =
4\Delta
\begin{pmatrix}
1 + z^* \partial_{z^*} & z \partial_{z^*} \\
z^* \partial_z & 1 + z \partial_z
\end{pmatrix},
\label{eq:Hint}
\end{equation}
responsible for spin--orbit mixing.

The scalar part $\hat H_0$ preserves rotational symmetry and does not depend on polarization, 
whereas the interaction term $\hat H_{\mathrm{int}}$ breaks this symmetry by coupling the circular components $e_\pm$. 
As a result, spin--orbit interaction arises, manifested in the splitting of modes and in polarization-dependent corrections 
to the propagation constants. This operator formulation exposes the underlying oscillator structure and serves as the basis for the bosonic representation introduced in the next subsection. This representation will subsequently be employed to analyze the vector mode spectrum.

\subsection{Bosonic Representation}

The scalar operator, Eq.~(\ref{eq:H0}), has the structure of a two-dimensional harmonic oscillator, 
a correspondence well established in quantum mechanics \cite{davydov2013quantum}. 
This motivates the introduction of bosonic ladder operators adapted to the complex transverse coordinates:

\begin{equation}
\begin{aligned}
a &= \frac{1}{\sqrt{V}}\,\partial_{z^*} + \frac{\sqrt{V}}{2}\, z,
&\qquad
a^\dagger &= -\frac{1}{\sqrt{V}}\,\partial_{z} + \frac{\sqrt{V}}{2}\, z^*, \\[6pt]
b &= \frac{1}{\sqrt{V}}\,\partial_{z} + \frac{\sqrt{V}}{2}\, z^*,
&\qquad
b^\dagger &= -\frac{1}{\sqrt{V}}\,\partial_{z^*} + \frac{\sqrt{V}}{2}\, z.
\end{aligned}
\label{eq:bosonic_operators}
\end{equation}

These operators satisfy the canonical commutation relations
\begin{equation}
[a,a^\dagger]=1,
\qquad
[b,b^\dagger]=1,
\qquad
[a,b]=[a,b^\dagger]=0.
\label{eq:bosonic_commutators}
\end{equation}

Substituting Eq.~(\ref{eq:bosonic_operators}) into the scalar operator Eq.~(\ref{eq:H0}) yields
\begin{equation}
H_0 = 2V(N_a + N_b + 1)\,\mathbb{I},
\label{eq:H0_bosonic}
\end{equation}
where $N_a=a^\dagger a$ and $N_b=b^\dagger b$. Rotational symmetry is encoded in
\begin{equation}
L_z = N_b - N_a.
\label{eq:Lz_bosonic}
\end{equation}

Using these definitions in the interaction operator Eq.~(\ref{eq:Hint}) and performing normal ordering, the full operator acquires the bosonic matrix form
\begin{equation}
\hat H =
\Big[2V(N_a+N_b+1) + 2\Delta\Big]\mathbb{I}
+ 2\Delta
\begin{pmatrix}
-\,L_z + ab - a^\dagger b^\dagger &
a^2 - (b^\dagger)^2 \\[6pt]
- (a^\dagger)^2 + b^2  &
L_z + ab - a^\dagger b^\dagger
\end{pmatrix}.
\label{eq:H_bosonic_matrix}
\end{equation}

Equivalently, Eq.~(\ref{eq:H_bosonic_matrix}) can be expressed in Pauli form:
\begin{equation}
\hat H =
\Big[2V(N_a + N_b+1)+2\Delta(1+ab - a^\dagger b^\dagger)\Big]\,\mathbb I
-2\Delta L_z \sigma_z
+2\Delta\Big(a^2\sigma_+ + b^2\sigma_- - (a^\dagger)^2\sigma_- - (b^\dagger)^2\sigma_+\Big),
\label{eq:H_bosonic_pauli}
\end{equation}
where $\sigma_\pm=\tfrac12(\sigma_x\pm i\sigma_y)$ are the transition
operators in the circular-polarization basis. The diagonal term proportional
to $\sigma_z$ describes polarization-dependent splitting, whereas the
$\sigma_\pm$ terms couple the two circular polarization components and give
rise to spin--orbit interaction.

Physically, the $\sigma_\pm$ terms couple the orbital and polarization degrees
of freedom by mixing the circular components $e_+$ and $e_-$. Together with
the diagonal contribution proportional to $\sigma_z$, they describe the
spin--orbit interaction responsible for lifting the degeneracy of the scalar
oscillator spectrum and producing polarization-dependent corrections to the
propagation constants.

In this representation, the transverse vector-wave problem is mapped onto a
coupled two-mode bosonic system with internal spinor structure. The operator
contains number-conserving terms, mode-exchange contributions, and pair
creation/annihilation terms, with the orbital imbalance described by $L_z$.
The operators $a$, $a^\dagger$, $b$, and $b^\dagger$ should be understood as
algebraic tools arising from the equivalence with the two-dimensional harmonic
oscillator rather than as quantum operators; no quantization of the
electromagnetic field is implied.

This bosonic formulation provides the natural basis for the spectral analysis
of vector modes presented in the following section.

\section{Spectral Analysis of Guided Modes}

Having established the bosonic representation of the vector wave equation, we now turn to the spectral properties of the guided modes. The operator formulation developed in the previous section naturally separates the problem into a scalar harmonic-oscillator contribution and vector corrections associated with spin--orbit interaction.

We begin by analyzing the scalar approximation, where the polarization components are decoupled and the transverse dynamics reduces to that of a two-dimensional isotropic harmonic oscillator. This provides a complete set of unperturbed eigenmodes that serve as a natural basis for the full vector problem.

Subsequently, motivated by the finite spectral window relevant for weak-guidance perturbations, we introduce a finite-dimensional truncation of the modal Hilbert space. This construction retains the lowest oscillator states while preserving the essential symmetry structure of the problem.

Finally, we investigate the spectrum of the resulting truncated operator and examine how the vector interaction modifies the harmonic-oscillator degeneracies. Particular attention is paid to the role of orbital angular momentum and to the emergence of polarization-dependent level splitting.

\subsection{Scalar Approximation and Unperturbed Modes}

The scalar operator $H_0$ introduced in Eq.~(\ref{eq:H0_bosonic}) is formally
equivalent to the two-dimensional isotropic harmonic oscillator. Consequently,
the unperturbed spectrum exhibits the characteristic degeneracy of the
isotropic oscillator and can be organized into finite-dimensional SU(2)
multiplets. This structure provides the natural basis for analyzing the action
of the spin--orbit interaction introduced in Eq.~(\ref{eq:Hint}), which couples
states within and between these oscillator manifolds.

The ground state is defined by the vacuum conditions
\begin{equation}
a |0,0\rangle = b |0,0\rangle = 0 ,
\label{eq:vacuum_state}
\end{equation}
where the annihilation operators $a$ and $b$ were introduced in Eq.~(\ref{eq:bosonic_operators}). In the coordinate representation, this state corresponds to the normalized Gaussian mode
\begin{equation}
\psi_0(z,z^*) =
\sqrt{\frac{V}{\pi}}
\exp\!\left(-\frac{V}{2} z z^*\right) ,
\label{eq:ground_state_wavefunction}
\end{equation}
which coincides with the fundamental guided mode of a parabolic-index fiber in the weak-guidance regime \cite{snyder1983optical,ghatak1998introduction}.

The complete set of excited scalar modes is generated algebraically through repeated application of the creation operators,
\begin{equation}
|n,m\rangle =
\frac{(a^\dagger)^m (b^\dagger)^n}{\sqrt{m!\,n!}}
|0,0\rangle .
\label{eq:fock_states}
\end{equation}

These states form a complete orthonormal eigenbasis of the scalar operator $H_0$, Eq.~(\ref{eq:H0_bosonic}),
\begin{equation}
H_0 |n,m\rangle =
2V(n+m+1)\,|n,m\rangle .
\label{eq:h0_eigenvalue}
\end{equation}

The eigenvalues in Eq.~(\ref{eq:h0_eigenvalue}) depend only on the total excitation number $N=n+m$, implying an $(N+1)$-fold degeneracy of each energy level.

This degeneracy is associated with the SU(2) dynamical symmetry of the
two-dimensional isotropic oscillator. Introducing the Schwinger generators
\begin{equation}
J_+ = b^\dagger a, \qquad
J_- = a^\dagger b, \qquad
J_3 = \frac{1}{2}\left(b^\dagger b-a^\dagger a\right),
\label{eq:schwinger_generators}
\end{equation}
one obtains the SU(2) algebra
\begin{equation}
[J_3,J_\pm]=\pm J_\pm,
\qquad
[J_+,J_-]=2J_3 .
\label{eq:su2_commutators}
\end{equation}
Each eigenspace with fixed excitation number \(N\) therefore forms an
irreducible SU(2) representation with angular momentum \(j=N/2\). The
corresponding representation dimension,
\(2j+1=N+1\), exactly reproduces the degeneracy of the isotropic oscillator.

While the Fock basis (\ref{eq:fock_states}) provides the most convenient framework for the perturbative analysis developed below, the same eigenstates admit familiar coordinate-space realizations. In the complex coordinate representation, the states $|m,n\rangle$ are represented by the complex Hermite functions \cite{ismail2015complex},
\begin{equation}
\psi_{n,m}(z,z^*) =
\sqrt{\frac{V}{\pi}}
\frac{1}{\sqrt{m!\,n!}}
H_{n,m}\!\left(\sqrt{V}z,\sqrt{V}z^*\right)
e^{-V zz^*/2} ,
\label{eq:complex_hermite_modes}
\end{equation}
where
\begin{equation}
H_{n,m}(z,z^*) =
(-1)^{m+n}
e^{zz^*}
\partial_{z^*}^{\,n}
\partial_z^{\,m}
e^{-zz^*} .
\label{eq:complex_hermite_definition}
\end{equation}

An equivalent description is obtained in cylindrical coordinates,
$z=re^{i\phi}$, where the same eigenspaces are represented by
Laguerre--Gaussian modes \cite{snyder1983optical},
\begin{equation}
\psi_{n_r,\ell}(r,\phi)
\propto
r^{|\ell|}
e^{-V r^2/2}
L_{n_r}^{|\ell|}(V r^2)
e^{i\ell\phi},
\label{eq:laguerre_gaussian_modes}
\end{equation}
where $n_r=\min(m,n)$ is the radial index and $\ell=n-m$ is the orbital
angular momentum index. In the following, the notation $LG_{n_r}^{\ell}$ is
used for the corresponding Laguerre--Gaussian mode. The azimuthal factor
$e^{i\ell\phi}$ determines the vortex structure of the mode: for
$\ell\neq0$ the field carries orbital angular momentum and has a phase
singularity on the fiber axis, whereas $\ell=0$ corresponds to a
non-vortex mode. The radial index $n_r$ determines the number of radial
intensity nodes through the associated Laguerre polynomial.

In this representation the spectrum takes the form
\begin{equation}
E_{n_r,\ell}
=
2V\left(2n_r+|\ell|+1\right),
\label{eq:laguerre_spectrum}
\end{equation}
which is equivalent to Eq.~(\ref{eq:h0_eigenvalue}). Comparison of
Eqs.~(\ref{eq:h0_eigenvalue}) and (\ref{eq:laguerre_spectrum}) yields $N=2n_r+|\ell|$.

The orbital angular momentum structure follows directly from Eq.~(\ref{eq:Lz_bosonic}),
\begin{equation}
L_z |n,m\rangle =
\ell\,|n,m\rangle .
\label{eq:lz_eigenstate}
\end{equation}

Accordingly, in the Fock basis (\ref{eq:fock_states}) the creation operators change the orbital angular momentum quantum number according to
\begin{equation}
a^\dagger:\ \ell \rightarrow \ell-1,
\qquad
b^\dagger:\ \ell \rightarrow \ell+1 .
\label{eq:creation_operators_ladder}
\end{equation}

In the Laguerre--Gaussian parametrization (\ref{eq:laguerre_gaussian_modes}), however, these operations do not generally preserve the radial quantum number $n_r$; therefore Eq.~(\ref{eq:creation_operators_ladder}) should be understood as referring to the Fock-state labels $(n,m)$ rather than to a pure ladder action on $\ell$ at fixed $n_r$.

Thus, the scalar eigenmodes admit three equivalent realizations. In the algebraic formulation they appear as Fock states generated from the vacuum by the creation operators, Eq.~(\ref{eq:fock_states}), which directly expose the oscillator and SU(2) symmetry structure. In the coordinate representation, the same states are described by complex Hermite functions, Eqs.~(\ref{eq:complex_hermite_modes})--(\ref{eq:complex_hermite_definition}), providing a natural Cartesian basis for the transverse field distribution. Alternatively, they can be represented by Laguerre--Gaussian modes, Eq.~(\ref{eq:laguerre_gaussian_modes}), characterized by the radial and orbital quantum numbers $(n_r,\ell)$ and possessing the equivalent spectrum given by Eq.~(\ref{eq:laguerre_spectrum}). The correspondence between these descriptions is established through the relations $\ell=n-m$ and $N=2n_r+|\ell|$, which connect the occupation-number and angular-momentum parametrizations of the same degenerate eigenspaces. In the following sections, the Fock representation will be adopted as the primary working basis, since it renders the SU(2) multiplet structure explicit and allows the spin--orbit interaction operator $H_{\mathrm{int}}$ to be treated algebraically within each degenerate manifold.

\subsection{Finite-Dimensional Mode Truncation}

The Laguerre--Gaussian modes introduced in
Eq.~(\ref{eq:laguerre_gaussian_modes}) form an infinite set of guided states
labelled by the radial and orbital quantum numbers $(n_r,\ell)$. Their spatial
localization is controlled by the confinement parameter $V$ introduced in
Eq.~(\ref{eq:UV_parameters}), which determines the strength of the effective
parabolic potential.

A convenient measure of the modal localization is the mean-square radius,
\begin{equation}
\langle r^2\rangle
=
\frac{2n_r+|\ell|+1}{V}
=
\frac{N+1}{V},
\label{eq:mean_square_radius}
\end{equation}
where $N=2n_r+|\ell|$. Thus, higher excitation manifolds have larger
transverse extent, while increasing $V$ enhances confinement. Since the fiber
radius is normalized to unity, sufficiently high-$N$ modes become
sensitive to boundary-induced deviations from the ideal parabolic-index
approximation.

The unperturbed spectrum,
Eq.~(\ref{eq:h0_eigenvalue}), is organized into degenerate SU(2) multiplets
labelled by $N$. Equation~(\ref{eq:mean_square_radius}) provides an estimate
for the number of well-confined multiplets supported by the waveguide:
the condition $N+1\lesssim V$ determines the maximal excitation scale that remains localized inside the
guiding region. In particular, retaining the multiplets with $N\leq2$ requires
approximately $V\gtrsim3$, whereas the next manifold, $N=3$, becomes relevant
only for $V\gtrsim4$. We therefore focus on the regime
$3\lesssim V<4$, where the lowest three oscillator multiplets are well
confined and higher excitations are increasingly affected by finite-core
corrections.

In the Fock representation (\ref{eq:fock_states}), the truncated scalar
subspace is spanned by
\begin{equation}
\mathcal{H}_{\mathrm{tr}}
=
\Bigl\{
|0,0\rangle,\,
|1,0\rangle,\,
|0,1\rangle,\,
|2,0\rangle,\,
|1,1\rangle,\,
|0,2\rangle
\Bigr\},
\label{eq:truncated_basis}
\end{equation}
which contains all oscillator states with $N\leq2$. The resulting scalar
Hilbert space is six-dimensional. Including the two circular polarization
components doubles the basis size and yields a twelve-dimensional vector
space in which the spin--orbit interaction of Eq.~(\ref{eq:Hint}) can be
represented by a finite matrix while preserving the SU(2) structure of the
lowest guided modes.

This truncation is analogous to the lowest-Landau-level approximation in the
quantum Hall effect~\cite{jain2007composite}, where the dynamics is projected
onto a restricted set of strongly confined states and higher excitations are
suppressed by an energy gap. Here, the confinement parameter $V$ controls both
the transverse localization and the separation between oscillator manifolds.

Therefore, in the regime $3\lesssim V<4$, the projection onto the
finite-dimensional subspace with $N\leq2$ provides a self-consistent
description of the guided field. Corrections associated with higher
oscillator manifolds are suppressed by their larger transverse extent and
increased sensitivity to the finite boundary of the guiding core.
\subsection{Spectral Structure in the Finite-Dimensional Basis}

Within the truncation \(N\leq2\) established in the previous section, the
transverse field dynamics is restricted to a finite-dimensional Hilbert space
spanned by the lowest harmonic-oscillator manifolds. Importantly, this
truncation acts on the excitation number rather than on the spatial structure
of the modes, and therefore preserves the underlying bosonic algebra and its
SU(2) multiplet structure.

In this representation, the transverse vector operator
(\ref{eq:H_bosonic_matrix}) is projected onto the truncated basis and acquires
a finite-dimensional matrix representation acting on the tensor product of
orbital and polarization degrees of freedom. The spectral problem is
therefore reduced to the diagonalization of a finite-dimensional operator with
an explicit invariant-sector structure.

A key simplifying feature of the model is the exact conservation of excitation
parity,
\begin{equation}
\Pi=(-1)^{N_a+N_b},
\label{eq:parity_operator}
\end{equation}
which is preserved by both the scalar contribution and the spin--orbit
interaction. As a result, the Hilbert space decomposes into invariant even and
odd sectors. The selection rules of the interaction further imply changes of
excitation number only by \(\pm2\), ensuring the complete decoupling of parity
sectors within the truncated basis.

The odd sector consists solely of the \(N=1\) manifold and is therefore
diagonal in the Fock basis. All nontrivial spectral restructuring is confined
to the even sector, composed of the \(N=0\) and \(N=2\) manifolds, where
quadratic bosonic terms generate nontrivial mode hybridization.

\subsubsection{Odd Sector ($N=1$)}

Within the truncated Hilbert space defined in Eq.~(\ref{eq:truncated_basis}),
the odd-parity sector is spanned exclusively by the first excited oscillator
manifold \(N=1\) and the two circular polarization states,
\begin{equation}
\mathcal{H}_{\mathrm{odd}}
=
\Big(
|0,1,+\rangle,\,
|1,0,+\rangle,\,
|0,1,-\rangle,\,
|1,0,-\rangle
\Big).
\label{eq:odd_basis}
\end{equation}
The quadratic bosonic terms in Eq.~(\ref{eq:H_bosonic_matrix}) change the total
excitation number only by even integers and therefore have vanishing matrix
elements within the \(N=1\) manifold. The remaining contribution is diagonal
and originates from the orbital term \(\pm L_z\), with
\(L_z=N_b-N_a\), together with the uniform shift
\(2[V(N+1)+\Delta]\).

Consequently, the projected operator in the odd sector is diagonal in the
Fock-polarization basis (\ref{eq:odd_basis}). Its spectrum consists of two
doubly degenerate levels,
\begin{equation}
E=4V,
\qquad
E=4V+4\Delta ,
\end{equation}
separated by the vector-induced splitting \(\Delta E=4\Delta\).
The lower doublet is formed by the states
\(|1,0,+\rangle\) and \(|0,1,-\rangle\), whereas the upper doublet consists of
\(|0,1,+\rangle\) and \(|1,0,-\rangle\).

In contrast, the even sector contains coupled \(N=0\) and \(N=2\) manifolds,
where quadratic bosonic terms generate mode hybridization. Thus, within the
truncated model, all nontrivial polarization--orbital mixing is confined to
the even-parity sector, while the odd sector remains a pair of unmixed
spectral doublets.
\subsubsection{Even Sector ($N=0,2$)}
The even-parity subspace contains the oscillator manifolds with total
excitation number
\[
N=N_a+N_b=0,\qquad N=2 .
\]
Although the ordering introduced in Eq.~(\ref{eq:truncated_basis}) is natural
for describing the SU(2) oscillator multiplets, it is not optimal for
revealing the coupling structure induced by the vector interaction. The
quadratic bosonic operators appearing in Eq.~(\ref{eq:H_bosonic_matrix})
couple specific combinations of orbital and polarization states, and therefore
a different ordering of the basis states is more convenient.
In particular, the operators \(ab\) and \(a^\dagger b^\dagger\) couple the vacuum manifold \(N=0\) with selected states of the \(N=2\) manifold, while the polarization-changing terms \(a^2\), \((b^\dagger)^2\), \((a^\dagger)^2\) and \(b^2\) generate additional couplings within the even-parity sector. Consequently, the operator (\ref{eq:H_bosonic_matrix}) has a non-diagonal representation in the original Fock basis.
Grouping together states connected by nonzero matrix elements of the projected
interaction operator, we introduce the reordered even-sector basis
\begin{equation}
\mathcal{H}_{\mathrm{even}}
=
\Big(
|0,0,+\rangle,\,
|1,1,+\rangle,\,
|0,2,-\rangle,\,
|0,0,-\rangle,\,
|1,1,-\rangle,\,
|2,0,+\rangle,\,
|0,2,+\rangle,\,
|2,0,-\rangle
\Big).
\label{eq:even_permuted_basis}
\end{equation}
In this basis, the matrix representation of the projected operator becomes
block diagonal, reflecting the decomposition into independent invariant
subspaces,
\begin{equation}
H_{\mathrm{even}}
=
H_1\oplus H_1\oplus H_3\oplus H_3 ,
\label{eq:even_block_decomposition}
\end{equation}
where the two nontrivial coupled sectors are identical \(3\times3\) blocks,
while the remaining two states form one-dimensional invariant subspaces.
The first invariant sector is
\begin{equation}
\mathcal H_1
=
\mathrm{span}
\{
|0,0,+\rangle,\,
|1,1,+\rangle,\,
|0,2,-\rangle
\},
\end{equation}
and the corresponding block is
\begin{equation}
H_1=
2\begin{pmatrix}
V+\Delta&
\Delta&
\sqrt{2}\,\Delta
\\[1ex]
-\Delta&
3V+\Delta&
0
\\[1ex]
-\sqrt{2}\,\Delta&
0&
3V-\Delta
\end{pmatrix}.
\label{eq:H1_block}
\end{equation}
The second invariant sector in the basis (\ref{eq:even_permuted_basis}),
\begin{equation}
\mathcal H_1'
=
\mathrm{span}
\{
|0,0,-\rangle,\,
|1,1,-\rangle,\,
|2,0,+\rangle
\},
\end{equation}
is unitarily equivalent to the first (the equivalence is realized by the global
polarization flip \(+\leftrightarrow-\) together with the interchange
\(|0,2\rangle\leftrightarrow|2,0\rangle\)) and therefore yields the identical
matrix block \(H_1\) given in Eq.~(\ref{eq:H1_block}).
The remaining uncoupled states are
\[
|0,2,+\rangle ,
\qquad
|2,0,-\rangle ,
\]
for which the operator reduces to one-dimensional invariant blocks,
\begin{equation}
H_3=6V+6\Delta .
\label{eq:singlet_blocks}
\end{equation}

The decomposition (\ref{eq:even_block_decomposition}) demonstrates that the finite-dimensional Maxwell operator
does not require diagonalization of the full \(8\times8\) matrix. Instead, the
spectral problem separates into two identical cubic eigenvalue problems and
two degenerate uncoupled modes. The nontrivial vector-induced mode hybridization
is therefore fully contained within the two equivalent three-dimensional
invariant sectors.
\subsubsection{Eigenvalues and hybridized eigenmodes}

Owing to the block decomposition
(\ref{eq:even_block_decomposition}), the spectral problem within the truncated
subspace reduces to the analysis of a single three-dimensional block
(\ref{eq:H1_block}), since the second block is isospectral and the remaining
one-dimensional sectors are already diagonal. For
\(|\Delta|/V\ll1\), this block can be treated perturbatively.

Within this block, the state $|0,0,+\rangle$ is separated from the remaining
two states by an energy gap of order \(2V\), while the coupling matrix elements
between these states are proportional to \(\Delta\). Therefore, the state
$|0,0,+\rangle$ can be regarded as the low-excitation component, whereas
$|1,1,+\rangle$ and $|0,2,-\rangle$ form a complementary higher-excitation
sector. The coupling between these sectors is weak and controlled by the small
parameter \(\Delta/V\).

The present truncation contains only the lowest oscillator manifolds that
remain well confined within the parabolic-core approximation. Higher
oscillator sectors have progressively larger transverse extent and are
increasingly affected by finite-core corrections; therefore, they do not
necessarily correspond to well-confined guided modes of the actual fiber.
Nevertheless, such sectors can contribute virtually to the low-order modes
through the vector coupling.

The Schrieffer--Wolff transformation \cite{schrieffer1966relation}
provides a systematic way to eliminate this coupling perturbatively.
It consists of a near-identity transformation that block-diagonalizes
the operator order by order in \(\Delta/V\). This approach incorporates the
virtual contributions of higher oscillator sectors into an effective operator
acting within the low-excitation subspace.

Applying the Schrieffer--Wolff transformation to the block \(H_1\), Eq.~\eqref{eq:H1_block},
yields an effective operator within the selected oscillator sector.
Diagonalization of this effective operator gives
\begin{equation}
\begin{aligned}
E_1
&=
2V+2\Delta
+
\frac{3\Delta^2}{V}
+
O\!\left(\frac{\Delta^3}{V^2}\right),
\\[1ex]
E_2
&=
6V+2\Delta
-
\frac{\Delta^2}{V}
+
O\!\left(\frac{\Delta^3}{V^2}\right),
\\[1ex]
E_3
&=
6V-2\Delta
-
\frac{2\Delta^2}{V}
+
O\!\left(\frac{\Delta^3}{V^2}\right).
\end{aligned}
\label{eq:hybrid_energies}
\end{equation}

These eigenvalues coincide with the second-order perturbative results obtained
directly from the matrix eigenvalue problem. This agreement reflects the fact
that both approaches produce the same effective matrix in the projected
subspace up to second order in the small parameter \(\Delta/V\).

The corresponding eigenmodes are obtained by restoring the perturbative
mixing between the low- and high-energy sectors. To first order in
\(\Delta/V\), they are given by
\begin{equation}
\begin{aligned}
|\psi_1\rangle
&=
|0,0,+\rangle
+
\frac{\Delta}{2V}|1,1,+\rangle
+
\frac{\sqrt{2}\,\Delta}{2V}|0,2,-\rangle
+
O\!\left(\frac{\Delta^2}{V^2}\right),
\\[1ex]
|\psi_2\rangle
&=
|1,1,+\rangle
+
\frac{\Delta}{2V}|0,0,+\rangle
+
O\!\left(\frac{\Delta^2}{V^2}\right),
\\[1ex]
|\psi_3\rangle
&=
|0,2,-\rangle
+
\frac{\sqrt{2}\,\Delta}{2V}|0,0,+\rangle
+
O\!\left(\frac{\Delta^2}{V^2}\right).
\end{aligned}
\label{eq:hybrid_modes}
\end{equation}
Using the relations
\(N=2n_r+|\ell|\) and \(\ell=n-m\), the oscillator states forming the
hybrid modes in Eq.~(\ref{eq:hybrid_modes}) can be written in the
Laguerre--Gaussian basis, Eq.~(\ref{eq:laguerre_gaussian_modes}), as
\[
|0,0\rangle \rightarrow LG_0^{0},\qquad
|1,1\rangle \rightarrow LG_1^{0},\qquad
|0,2\rangle \rightarrow LG_0^{-2}.
\]
Thus, the lowest hybrid mode remains predominantly the fundamental Gaussian
profile, but the vector correction adds a small contribution from a higher
radial excitation and, more importantly, from a vortex Laguerre--Gaussian
component with orbital index \(\ell=-2\) and opposite circular polarization.
In other words, the spin--orbit interaction converts the scalar Gaussian mode
into a weak polarization--orbital hybrid, in which the polarization structure
is accompanied by a corresponding vortex component of the transverse field.
The strength of this admixture is controlled by the small parameter
\(\Delta/V\).

The second invariant sector, \(\mathcal{H}_1'\), is isospectral and possesses
identical mixing amplitudes. Its eigenmodes follow from the above expressions
by the substitutions
\begin{equation}
|0,0,+\rangle
\leftrightarrow
|0,0,-\rangle,
\qquad
|1,1,+\rangle
\leftrightarrow
|1,1,-\rangle,
\qquad
|0,2,-\rangle
\leftrightarrow
|2,0,+\rangle .
\end{equation}

Thus, the vector interaction hybridizes only states belonging to the same
parity-preserving invariant sector. In particular, the fundamental Gaussian
mode acquires admixtures from the \(N=2\) oscillator manifold with amplitudes
of order \(\Delta/V\), whereas the corresponding eigenvalue correction appears
only at second order. The Schrieffer--Wolff transformation makes explicit that
these energy shifts originate from virtual transitions to the high-energy
oscillator states. The resulting hybridized modes are therefore controlled by
the single dimensionless parameter \(\Delta/V\).
\subsubsection{Summary of the finite-dimensional spectral structure}

The finite-dimensional projection reveals that the vector correction preserves
the underlying oscillator structure while reorganizing the degenerate SU(2)
multiplets into parity-protected invariant sectors. The exact conservation
of excitation parity, Eq.~(\ref{eq:parity_operator}), provides the fundamental
classification of the truncated spectrum and leads to the block decomposition
of the even sector in Eq.~(\ref{eq:even_block_decomposition}).

The odd-parity manifold remains free of mode hybridization. Since the
quadratic terms in Eq.~(\ref{eq:H_bosonic_matrix}) change the excitation number
only by even integers, the $N=1$ manifold remains diagonal in the
Fock--polarization basis (\ref{eq:odd_basis}). The vector interaction therefore
appears only through a polarization-dependent splitting of otherwise
unchanged oscillator modes.

The even sector contains the essential vector-induced modification of the
spectrum. The coupling rules of the bosonic interaction reorganize the
$N=0$ and $N=2$ manifolds into independent invariant subspaces,
Eqs.~(\ref{eq:even_permuted_basis})--(\ref{eq:H1_block}), where orbital and
polarization degrees of freedom become hybridized. The resulting three-level
blocks produce the eigenvalue corrections summarized in
Eq.~(\ref{eq:hybrid_energies}) and the corresponding hybrid eigenmodes given in
Eq.~(\ref{eq:hybrid_modes}). In particular, the fundamental Gaussian mode is
not an exact eigenstate of the vector Maxwell operator in the presence of the
vector correction: it acquires small admixtures of excited oscillator states
with amplitudes of order $\Delta/V$, whereas the corresponding spectral shift
appears only in second order, $O(\Delta^2/V)$.

In the Laguerre--Gaussian representation, this hybridization has a direct
orbital interpretation. The fundamental mode couples to higher oscillator LG
components with different radial and orbital indices, including vortex
contributions carrying nonzero orbital angular momentum. Thus, the vector
correction transforms scalar oscillator modes into polarization--orbital
hybrid states, where the spatial vortex structure is correlated with the
circular polarization degree of freedom.

Therefore, within the truncated oscillator space, the vector Maxwell operator
is reduced to a set of symmetry-controlled spectral problems: polarization
splittings in the odd sector and perturbatively hybridized
polarization--orbital modes in the even sector. This decomposition provides an
explicit analytical description of how vector corrections modify the scalar
SU(2) oscillator spectrum of a parabolic graded-index fiber within the
validity of the finite-dimensional truncation.

\section{Discussion}

The present analysis provides an algebraic description of vector guided-wave
propagation in a parabolic graded-index fiber by mapping the transverse
Maxwell problem onto a two-dimensional oscillator representation. The
bosonic formulation, Eq.~(\ref{eq:H_bosonic_matrix}), preserves the harmonic
oscillator structure of the scalar problem while incorporating the
polarization-dependent corrections associated with the vector nature of the
electromagnetic field.

In the scalar limit, the guided modes form degenerate SU(2) oscillator
multiplets characterized by the excitation number \(N\). The vector
interaction partially removes these degeneracies through polarization-dependent
terms and introduces coupling between the orbital and polarization degrees of
freedom. As a consequence, the eigenmodes of the full Maxwell operator are no
longer pure oscillator states but become hybrid polarization--orbital
superpositions.

A central result of the finite-dimensional analysis is that this hybridization
is governed by the symmetry and selection rules of the quadratic interaction
terms rather than by the size of the truncated basis. The conservation of
excitation parity, Eq.~(\ref{eq:parity_operator}), separates the Hilbert space
into independent invariant sectors. The odd sector remains diagonal because
the interaction terms in Eq.~(\ref{eq:H_bosonic_matrix}) cannot couple states
within the \(N=1\) manifold. In contrast, the even sector contains coupled
\(N=0\) and \(N=2\) manifolds, where the vector interaction mixes oscillator
states belonging to the same invariant subspace.

The resulting three-dimensional blocks,
Eq.~(\ref{eq:H1_block}), provide the simplest example of vector-induced mode
hybridization. In particular, the fundamental Gaussian mode is mixed with
excited oscillator states according to Eq.~(\ref{eq:hybrid_modes}), acquiring
\(N=2\) admixtures with amplitudes of order \(\Delta/V\). Although this mixing
appears already at first order in the eigenvectors, the corresponding
propagation-constant corrections arise only at second order,
Eq.~(\ref{eq:hybrid_energies}), reflecting their origin as virtual transitions
between oscillator manifolds. Thus, the vector correction modifies the scalar
SU(2) spectrum through two distinct mechanisms: direct polarization-dependent
splittings and interaction-induced hybridization of orbital and polarization
degrees of freedom.

The finite-dimensional projection is controlled by the spatial confinement of
the oscillator modes. The increase of the transverse extent with excitation
number, Eq.~(\ref{eq:mean_square_radius}), provides the physical basis for
retaining only the lowest oscillator manifolds in the truncated space,
Eq.~(\ref{eq:truncated_basis}). Higher excitation sectors can be incorporated
systematically when stronger confinement or higher-order corrections are
required.

From this perspective, the parabolic graded-index fiber represents a
particularly transparent system in which the interplay between oscillator
symmetry and vector electromagnetic structure can be analyzed analytically.
The oscillator representation establishes a direct connection between Maxwell
wave propagation and algebraic methods, while the finite-dimensional spectral
construction provides an explicit description of polarization--orbital mode
hybridization induced by vector corrections.

\begin{acknowledgments}
The author is deeply grateful to his family for their constant support,
patience, and encouragement.
\end{acknowledgments}
--------------------------------------

\bibliography{maxwell_oscillator_grin}
\end{document}